\documentclass[runningheads]{llncs}
\usepackage[backend=biber]{biblatex}
\usepackage{graphicx}
\usepackage{xcolor}
\usepackage{makecell}
\usepackage[section]{placeins}

\usepackage{tabularray}
\usepackage{placeins}

\definecolor{headerblue}{HTML}{DDEBF7}
\definecolor{softred}{HTML}{F4CCCC}
\definecolor{softyellow}{HTML}{FFF2CC}
\definecolor{softgreen}{HTML}{D9EAD3}
\definecolor{softgrey}{HTML}{D9D9D9}
\definecolor{softorange}{HTML}{F9CB9C}
\definecolor{darkred}{HTML}{8B0000}
\usepackage[T1]{fontenc}
\usepackage{graphicx}
\begin{document}
\title{Governing model memory: the operationalisation of enforcement of
the right to erasure under the GDPR}
\titlerunning{Governing model memory}
%
\author{Stephanie von Maltzan\inst{1}}
\authorrunning{S. von Maltzan}
%
\institute{FIZ Karlsruhe/University of Maastricht
\email{stephanie.maltzan@fiz-karlsruhe.de}}
%
\maketitle              
\begin{abstract}
Deploying LLMs poses significant challenges for enforcing the right to erasure under Article 17 GDPR. Unlike traditional databases, LLMs lack mechanisms for the targeted removal of data and store information in distributed, probabilistic representations. Rather than diminishing fundamental rights, this technical complexity necessitates re-examining how the right to erasure is implemented and enforced under conditions of scale, opacity and probabilistic inference. This paper re-conceptualise the right to erasure as a governance mechanism for regulating informational power within LLMs. Erasure in LLMs should be considered not just a technical process, but a socio-technical enforcement procedure involving accountability, verification and institutional governance. Acknowledging that erasure in LLMs is not an all-or-nothing concept, but admits degrees of approximation, this paper examines how erasure obligations can be operationalised, rather than asking whether perfect erasure is technically achievable. However, approximation does not equate to permissiveness. The paper also assesses whether existing technical unlearning approaches can meet the legal standards for erasure and considers how much model architecture and training design constrain or enable compliance. It argues that GDPR-compliant erasure in LLMs cannot be achieved merely by suppressing output, as is currently done in practice, but requires verifiable elimination of a data point’s influence on the model.

\end{abstract}
\section{Overview}
Large language models (LLMs), including GPT-4, have catalysed a paradigm shift in information processing, finding widespread application across diverse fields and marking a transformative era in how humans interact with and leverage artificial intelligence (AI). Whilst these models offer considerable advantages \cite{OECD2024AssessingFutureAIRisks, bommasani2021opportunities}, they also present challenges in terms of effective implementation of data subjects' rights \cite{Shrishak2024AIComplexAlgorithmsEDPB}. Given that LLMs are trained and enhanced using a vast amount of data, including personal data, these processing operations must comply with the General Data Protection Regulation (GDPR). However, their connectionist architecture challenges the fundamental principles of the GDPR, especially the right to erasure, Article 17 GDPR. This right confers upon data subjects the ability to request erasure of their personal data at each stage of the model phase, under specific conditions, with the aim of granting individuals control  over their digital footprint post-processing. Notwithstanding the legal mandate, the intrinsic nature of LLMs poses considerable challenges to the enforcement of this right, as they integrate and disseminate learned (personal) information across a multitude of variables, making it difficult \cite{Chang2024WhenAIRemembersTooMuch, Lobo2023RTBFInAI} to isolate and erase specific data points without retraining the model. The effectiveness of the right to erasure within LLMs is being questioned not only due to its technical architecture, but also because it is structurally undermined by a growing mismatch between the logic of contemporary AI development, which is scale-dependent and incentivises the collection and memorisation \cite{Brown2020WhenIM} of vast amounts of data, and the principle of data minimisation that underpins EU data protection law. LLMs exemplify this tension particularly acutely. This problem is exacerbated by the contextual interpretation of personal data under Article 4(1) and Recital 26 GDPR. In a given context, information that seems insignificant in isolation may become personal data when it relates, directly or indirectly, to an identifiable individual.

Unlike databases \cite{FoschVillaronga2019HumansForget}, which store records in indexed fields, the architecture of LLMs generally involves internalising training corpora through a process of high-dimensional vectorisation, multi-head self-attention and feed-forward networks. Statistical representations of data are encoded across distributed parameter spaces, creating a state of deep data entanglement. This gives rise to two problems, which will be described in simplified terms here. Models have been shown to generalises patterns, learning syntactic structures and common phrases, but they can also memorise \cite{Brown2020WhenIM, Zhang2025MemoryInLLMs, desfontainesblog20250113} specific sequences. This is especially likely for content that is either rare or frequently repeated. This persistence results in an accountability gap, whereby models regurgitate personal information verbatim, even when the original source data has been erased. Secondly, the process of tracking the provenance of each learned parameter back to specific training data is rendered considerably complex by current techniques. This leads to a non-retrievability paradox: while individual data points cannot easily be located – a topic that will not be discussed in this paper – or erased in the traditional sense, once data has been used for training purposes, its influence becomes diffused \cite{Hine2024SupportingTrustworthyAIThroughMachineUnlearning} throughout the model's architecture, making it difficult to isolate and erase specific data points without retraining the model. This has led to a reality in which erasure is either deemed infeasible or so narrowly interpreted that its enforcement becomes largely symbolic \cite{Heise2024CopilotDefamation, Reuters2023ChatGPTDefamationGDPR, NOYB2025ChatGPTFalseInformation}.

In light of this complexity, the prior normative question arises of what values Article 17 GDPR protects. In the context of LLMs, these values encompass not only individual control over personal data, but also dignity, reputational integrity, contextual obscurity, the power to challenge machine-generated narratives and trust in the practical enforceability of data subject rights. These values are anchored at the constitutional level in Articles 7 and 8 of the Charter of Fundamental Rights of the European Union (CFR), which protect private life and personal data. They also shape the limits of regulatory balancing: under Article 52(1) CFR, any limitation on these rights must respect their essence and comply with the principle of proportionality \cite{Brkan2019EssenceEUFundamentalRights, Kuner2019EssenceFundamentalRights}. More broadly, they encompass the capacity of European law to regulate informational memory within AI systems. Under the GDPR, Article 17 GDPR should therefore be understood as both an individual remedy and a concrete manifestation of the accountability principle. Where Article 17 GDPR applies, controllers must be able to act on requests and demonstrate compliance. From this perspective, erasure is not only a matter of individual redress; it is also part of the broader legal framework through which European law addresses the harmful use of personal data by AI systems, including the creation of highly invasive synthetic or semi-synthetic content. Not only are LLMs trained and deployed using vast amounts of data, including personal data, but they are also increasingly mediating access to information, generating knowledge claims and shaping public discourse, decision-making and commercial services. Deployment concentrates informational power in the hands of a small number of actors while diffusing the effects of data processing across society. In this context, data protection law not only regulates individual processing operations, but also operates as a governance framework aimed at constraining informational power, establishing accountability and safeguarding fundamental rights in contexts of scale, opacity and technical asymmetry. As such, it is part of the broader legal architecture through which European law seeks to govern informational memory in AI systems.

These governance issues matter because Article 17 GDPR is one of the focal points where privacy, dignity, reputational protection, accountability and European governance converge. If erasure cannot be verified in AI systems, the problem extends beyond any individual complaint. This raises the fundamental question of whether EU law can still govern informational memory on a large scale. This broader understanding also affects how Article 17 GDPR must be applied in the LLM context: the difficulty is not merely whether a controller must respond to an erasure request, but what compliance with such a request actually requires. Erasure claims may exist on a spectrum ranging from the erasure of a specific training record or output to the removal of traces of the data subject's information within the model itself. In light of this, the following questions arise: How can Article 17 GDPR be applied to LLMs and how can personal information be effectively erased?

\section{Related Work}\label{}
This paper explores the intersection of data protection law, machine learning and LLM governance. Relevant work spans several partially disconnected areas of literature, including legal analyses of the right to erasure \cite{Kranenborg2022GDPRArticle17, Ausloos2020RightToErasureOUP, Post2018DataPrivacyDignitaryPrivacy, ENISA2011RTBFExpectationsPractice}, technical research into privacy risks in machine learning \cite{Staab2023BeyondMemorization, Barbera2025AIPrivacyRisksMitigationsLLMs, shokri2017membership, carlini2019secret, yeom2018privacy, nasr2019comprehensive} and superficial discussions of machine unlearning as a compliance mechanism \cite{EDPB2024Opinion28AIModels, EDPS2024MachineUnlearningTechSonar, Bilsin2024NavigatingEUDPLawRTBFTextProducers}. The technical component in this paper does not seek to provide empirical benchmarking or propose new technical insights. Rather, it employs a conceptual and architectural analysis of LLMs, informed by computer science literature on model training, memorisation, inference and machine unlearning to critically apply the right to erasure within the context of LLMs. Literature on machine unlearning \cite{Xu2025MachineUnlearningSolutionsChallenges, Liu2024MachineUnlearningIn2024, thudi2022unrolling, xue2025towards, zhang2025right} demonstrate its potential to address the technical challenges of enforcing the right to erasure in LLMs. In particular, the SISA training approach introduced by Bourtoule \cite{bourtoule2021machine} could offer a feasible solution for scalable and efficient data removal. Several works in the literature \cite{zhang2025right, Lobo2023RTBFInAI, cohen2023control, bourtoule2021machine, Xu2025MachineUnlearningSolutionsChallenges, Golatkar2019EternalSunshine, Graves2021AmnesiacMachineLearning, nguyen2022markov, Warnecke2021UnlearningFeaturesLabels, kumar2023privacy} are motivated by the so called right to be forgotten (encapsulated by Article 17 GDPR) when developing machine unlearning approaches. However, few examples in the literature analyse the scope, proportionality and feasibility of Article 17 GDPR and machine unlearning approaches jointly. Furthermore, most technical approaches \cite{pmlr-v132-neel21a,zhang2025right, Lobo2023RTBFInAI} assume the right to be forgotten under the GDPR without any further legal analysis. This paper contributes to this body of work by offering an interdisciplinary legal-technical analysis of machine unlearning methods in the context of the right to erasure. The paper advances the discussion by applying proportionality and feasibility standards to specific technical strategies, while also highlighting the implementation gap between theoretical compliance and real-world practices within current LLM infrastructures. Instead of treating erasure as an exceptional or diminishing right, the paper shifts the focus from whether perfect erasure is technically feasible to how erasure obligations can be implemented and enforced in conditions involving probabilistic inference, architectural opacity and economic concentration. The latter, in particular, leads to a separate strand of literature on digital sovereignty. This strand examines the concentration of control over AI in the hands of a small number of private actors \cite{roberts2024digital, ferrari20257}, the EU's strategies for regulatory autonomy \cite{celeste2025eu} and the institutional construction of digital sovereignty on a foundation of data protection discourse \cite{turobov2026opening}. This strand of literature must be integrated into the Article 17 GDPR value debate.

\section{Legal Framework}\label{intro}
Since contemporary data processing increasingly takes place in contexts of scale, opacity and technical asymmetry, the right to erasure under Article 17 GDPR occupies a unique position among the rights guaranteed by the Regulation. This right allows individuals to request the erasure of their personal data, provided certain conditions are met. The aim is to give individuals control over their digital footprint after processing, acting as an ex post corrective mechanism. Despite the legal mandate, the intrinsic nature of LLMs poses considerable challenges to the enforcement of this right, as they integrate and disseminate learned information across a multitude of variables, making it difficult to isolate and erase specific data points \cite{Chang2024WhenAIRemembersTooMuch} without retraining the model. The effectiveness of the right to erasure within LLMs is being questioned not only due to its technical architecture, but also because it is structurally undermined by a growing mismatch between the logic of contemporary AI development, which is scale-dependent and incentivises the collection and memorisation \cite{Brown2020WhenIM} of vast amounts of data, and the principle of data minimisation that underpins EU data protection law. LLMs exemplify this tension particularly acutely.

When information contained within or extractable from an LLM is classified as personal data but erasure is considered too complex, resulting in erasure requests being rejected or only partially fulfilled, data subjects are effectively prevented from exercising their rights under Article 17 GDPR. This could potentially infringe \cite{CJEU2014GoogleSpainC131_12, CJEU2019GCvCNILC136_17, CJEU2019GoogleLLCvCNILC507_17, deVries2013BalancingFundamentalRights, Brkan2019EssenceEUFundamentalRights} (the essence of) the individual's fundamental right to privacy and data protection, as set out in Article 7 and 8 CFR. The author contends that justifying non-compliance with these requirements on the grounds of technical difficulties is untenable. LLMs are not exempt from the obligation of (full) erasure. 
However, from a legal-theoretical standpoint, Article 17 GDPR should not only be understood as physical or logical erasure\footnote{Erasure is not a standard term for data removal; rather, it refers to the secure deletion of data within digital systems. It is often termed data sanitisation in the field of information technology. For the purposes of this paper, these terms will be used synonymously.} but functionally \cite{EDPB2024Opinion28AIModels, ENISA2011RTBFExpectationsPractice, CNIL2025AIHowToSheets, DSBAustria2018ErasurePlaceholdersDecision, Garante2025ChatGPTFine,CJEUManni, CJEU2014GoogleSpainC131_12, CJEU2019GCvCNILC136_17, EDPB2019Guidelines5_2019RTBFSearchEngines}. This is evident from the fact that Article 17 GDPR is twofold in nature illustrating that the concepts of "erasure" and "forgotten" should be interpreted differently. Against this background, this research makes a distinction within Article 17 GDPR between erasure and the broader rationale of the right to be forgotten. This distinction is important in the context of LLMs as the law may sometimes require literal erasure, while in other situations, the value of “forgetting” can be achieved through equivalent functional forms of intervention, such as de-referencing or de-linking. This is in line with rulings by the Court of Justice of the European Union (CJEU), which have interpreted Article 17 GDPR as allowing for either limited (functional) or full erasure on a case-by-case basis, including restricting access (\textit{Manni} \cite{CJEUManni}) or removing the link between personal data and search results associated with the data subject's name (\textit{CNIL} \cite{CJEU2019GCvCNILC136_17}, \textit{Google Spain} \cite{CJEU2014GoogleSpainC131_12}). Similarly, the pragmatic stance of national data protection authorities \cite{EDPB2019Guidelines5_2019RTBFSearchEngines, EDPB2024Opinion28AIModels, CNIL2025AIHowToSheets, DSBAustria2018ErasurePlaceholdersDecision, Garante2025ChatGPTFine} suggests that, in the digital environment, some regulators may be more inclined to accept functional erasure over literal erasure. Whereas the latter involves the removal or destruction of relevant personal data, or its operative representation from a system or model, functional erasure is a measure that does not necessarily eliminate every trace of the information, but renders it effectively inaccessible, non-retrievable, non-linkable or otherwise inert for the relevant processing purpose. Therefore, the legal question is not necessarily whether every trace has been physically destroyed, but whether the controller has effectively neutralised the privacy risk that Article 17 GDPR is intended to remedy, as illustrated by \textit{Google Spain \cite{CJEU2014GoogleSpainC131_12}}. However, this assessment is necessarily case-specific and contingent on the prevailing state of the art.

Within the paradigm of LLMs, this assessment assumes a novel dimension. Given the flexibility in interpretation and implementation of Article 17 GDPR, the concept of erasure, encapsulating the right to be forgotten, could be conceptualised as a process of de-referencing, unlearning or rendering data inert. The objective \cite{Kranenborg2022GDPRArticle17, zhang2025right, Politou2018BackupsRTBF, CJEU2014GoogleSpainC131_12} is to reduce accessibility, dissemination and memory — not necessarily to require destruction in all cases. Consequently, there are numerous technical (unlearning) approaches to erasing personal information and preventing its further dissemination, depending on LLMs' technological infrastructure and access to training data. In this context, the controller’s access to the training data is crucial. Whether strict erasure is possible or whether measures closer to the right to be forgotten are feasible depends on which actor controls the relevant system layer. Therefore, access determines feasibility: stronger forms of erasure may be possible where training data and update processes are accessible, whereas control only at the downstream level may permit only suppression, de-referencing or similar measures. Depending on this, it could be considered reasonable to direct efforts towards restricting “access” to personal data as opposed to full erasure, particularly in circumstances where erasing data is deemed unfeasible \cite{Hawkins2022DecisionMakingRTBFML, FoschVillaronga2019HumansForget, ENISA2011RTBFExpectationsPractice}. 

This ambiguity lies within the legal framework itself. While Article 17 GDPR permits numerous technical (unlearning) approaches that comply with the concept of erasure and the right to be forgotten, it is unclear whether LLM providers and deployers are legally permitted to retain internal representations of personal information. The GDPR does not clarify the extent to which personal data must be erased \cite{FoschVillaronga2019HumansForget}. By analogy to CJEU ruling \textit{Google Spain} \cite{CJEU2014GoogleSpainC131_12} it could be conceivable that LLMs might, in certain circumstances, be permitted to retain internal representations of personal information - for the sake of model utility and costs involved - if robust controls are in place to prevent its regurgitation. The analogy is not without its limitations: while a search engine merely points to pre-existing external sources, LLMs have the capacity to produce new content, thereby increasing the risk that personal information may be reconstituted or inferred. Allowing controllers to retain internal representations would be a controversial stance, as it would effectively allow the model to retain a memory of the event. This raises the question: what constitutes the erasure or forgetting of a data point in the context of LLMs, and the feasibility of such an action?

\subsection{The normative foundation of Article 17 GDPR and the values it protects}\label{foundation}

The evolution of Article 17 GDPR is a response to changes in the control, storage and dissemination of personal information in the digital age during the last decades. Each stage of its development has been characterised by a corresponding increase in informational power. The right's roots can be traced back to three key sources: the French droit à l'oubli \cite{FRGov1, FRGov2}, German informational self-determination \cite{BVerfG} and Convention 108 \cite{Council}. In its early form, it can be described as a type of individual digital sovereignty. Following the partial translation into Directive 95/46/EC, \textit{Google Spain} adopted the right to the next stage of data processing, namely search engines. In the drafting of the GDPR it is furthermore apparent that the complexity and impracticality of comprehensive erasure must have been anticipated by the experts involved, albeit not directed towards LLMs. This is reflected in the GDPR proposal, which permitted restriction instead of erasure when it is technically challenging to erase personal data \cite{EUParl}, that is in effect the argument LLM providers and deployers make today. However, this option was removed from the final version of the GDPR, suggesting a shift towards rejecting technical obstacles as a sufficient legal justification for avoiding full erasure. Nevertheless, technical difficulties and cost constraints are part of the balancing act and are confined to the margins, as set out in Article 17(2), 19 and 17(3)(d) GDPR. However, they are not a core obligation under Article 17 GDPR.
LLMs represent a new stage in this process. Personal data and "memories about individuals" are not only stored in records or indexed, but also encoded in the parameters of LLMs. These systems are concentrated largely in the hands of a few providers and are disseminated on a large scale. History does not dictate how erasure must be implemented in such systems. However, it shows the choice that legislators have already made. It also shows the purpose of the right, which must be derived from the values that the relevant guarantees protect.

The right to erasure and to be forgotten must be derived from Article 8 CFR, read together with the protection of private life in Article 7 CFR. Six values can be identified. For each, LLMs create a specific form of exposure, and Article 17 GDPR is the principal legal means by which individuals can respond to it.

The most fundamental value underlying Article 17 GDPR is the right of individuals to \textbf{control} their personal data. This value is anchored in Article 8 CFR. By making processing conditional upon fairness, purpose limitation and a legitimate basis, and by guaranteeing access to and rectification of data, case law and research has identified individual control as the feature that gives data protection its unique purpose \cite{peers2021eu, kokott2013distinction}. The GDPR makes this explicit. According to Recital 7 GDPR, individuals should have control of their personal data, and the Regulation seeks to further strengthen this control (Recital 68, 75 and 85).
Control in this sense is not exhausted at the moment data is disclosed, Article 7(3), 5(1)(e), 17(1)(a), Recital 65 GDPR, \textit{Google Spain} \cite{CJEU2014GoogleSpainC131_12}, \textit{Manni} \cite{CJEUManni}.
Article 17 GDPR is one of the expression of this authority. In the LLM context, the data subject's control becomes frozen at the point of LLM training. Article 17 GDPR provides individuals with a key legal means of regaining control over information that has otherwise become inaccessible and beyond their control. It follows that erasure cannot be confined to training data and outputs. It must extend to the post-training effects of the data on the model itself.

\textbf{Dignity} informs what the essence of Article 7 and 8 CFR protects \cite{CJEU2004Omega, lenaerts2014eu}. In the context of erasure, dignity is about an individual's standing as the author of their own identity, rather than as an object represented by others. LLMs engage with this concept in an unique way. An LLM reconstructs a person from statistical associations and presents the result as \textit{knowledge}. When an individual is publicly represented by a machine-generated image that they cannot influence, the harm extends beyond informational damage to their identity. Furthermore, individuals have a legitimate interest in not being misrepresented. Where outputs concern serious personal narratives, such as allegations of crime or intimate matters, the controller's duties should be correspondingly stronger, both in the speed of intervention and in the depth of removal required.

By virtue of Article 52(3) CFR, Article 7 CFR, read alongside Article 8 of the European Convention on Human Rights (ECHR), protects \textbf{reputation and reputational integrity} \cite{echrPfeifer2007, echrGC2012}. Article 8(2) CFR complements this by requiring fair processing and guaranteeing rectification, a concept that is implemented by the GDPR through its accuracy principle, Article 5(1)(d), and Article 16 GDPR. LLMs threaten reputational integrity in two ways. Firstly, they can fabricate damaging statements about real people, and secondly, the remedy may itself create new falsehoods. Besides rectification, which may be even more difficult in this context, erasure is the means by which individuals can withdraw from such reconstruction and misrepresentation. Where rectification cannot be corrected, as is often the case for parametric memory, erasure becomes the only way to protect reputational integrity.

Though not secret, much personal information is obscure: it is scattered and difficult to find, embedded as it is in the contexts in which it was shared. EU law does not protect \textbf{(contextual) obscurity} as such, but it protects it indirectly the mechanisms set out in Article 7 and 8 CFR, as interpreted by case law. The European Court of Human Rights has held that the systematic collection or dissemination of publicly available data may interfere with private life \cite{echrsatak2017}, while \textit{Google Spain} \cite{CJEU2014GoogleSpainC131_12} recognised the threat that search engines pose by compiling "a more or less detailed profile " of a person from dispersed sources. This is further supported by Article 8 (2) CFR through purpose limitation, with its compatibility test based on the context of collection and the reasonable expectations of the data subject (Article 6(4), Recital 47 GDPR), which protects the contextual boundaries of information flows. LLMs surpass the capabilities of search engines. They synthesise information from multiple sources and infer attributes that no single source discloses. An LLM can make old or scattered information newly generatable without any index to remove. Even when every piece of data is public, obscurity is compromised. In comparison, delisting links from search engines restores obscurity by making information harder to find.

A right's effectiveness is dependent on two things: its enforcement and the \textbf{trust placed in that enforcement}, Article 8(3), 47, 52 (1) CFR \cite{CJEU2015SchremsI}. In the context of LLMs, erasure is a credence good. The data subject is unable to ascertain whether erasure has occurred, and assurances that cannot be verified independently do not reduce the asymmetry of information between the provider and the data subject. Verifiable erasure thereby becomes a legal requirement rather than a technical afterthought, Article 5(2), 24, 25 GDPR.

The final value of \textbf{control of informational power} is structural rather than individual. Data protection law protects individuals not only in isolated transactions, but also by constraining the power of those who hold information about many individuals, \cite{CJEU2014GoogleSpainC131_12, CJEU2023Meta}. Article 17 GDPR and the successful exercise of this right limit what a holder of informational power may retain. LLMs concentrate this power to an unprecedented degree. Providers (and deployers) control what their models learn and remember about individuals, how this information is expressed and whether and how it can be erased (or rectified). Because this power is concentrated in the infrastructures of a few actors, the protection of memory in LLMs is not only a matter of individual requests but also of systemic risk, which calls for external standards and supervisory review. The individual right to erasure and the right to be forgotten are therefore also collective instruments. It is one of the few mechanisms through which the law can impose externally defined limits on the memory of such systems.

These values are based on a shared premise. Control, dignity, reputational integrity and contextual obscurity can only be realised if someone can act on what a model learn and \textit{remembers} about an individual. Trust in the enforceability and constraint of informational power also requires this ability to be exercised legitimately. In LLMs, this ability primarily lies with the providers (and to some extent, the deployers), who are responsible for training, holding and modifying the models. Therefore, the question of who governs model memory is a matter of digital sovereignty.
Most definitions of digital (data) sovereignty are based on the concept of control. Floridi \cite{floridi2020fight} defines control as the ability to influence something and its dynamics, including the ability to check and correct deviations.  When applied to LLMs, this equates to the capacity to influence what information the model retains about individuals, the content of its output and the ability to erase this information. In this descriptive sense, providers (and deployers) clearly have sovereignity over model memory: The capacity to modify training data and weights \cite{ferrari20257}, adjudicate erasure requests and determine the application of technical remedies is reserved exclusively for a select few. In the words of Roberts \cite{roberts2024digital} they become quasi-sovereigns if they act without legitimacy. In the EU legal order, the rule of law provides the main criteria for legitimacy, Article 2 TEU. Measured against these criteria, providers' control over model memory raises three questions. First, is that control legitimate? Secondly, how far does erasure reach? Thirdly, who has the final say over a natural person's memory: the provider or the data subject (or the data protection authority on behalf of data subjects)? Article 17 GDPR, backed by independent supervision under Article 8(3) CFR, is one of the few mechanisms that may impose external constraints on this control, which will be analysed in the next sections.

\subsection{From training data to their influence: The extent of erasure required by Article 17 GDPR}\label{influence}
GDPR was written with traditional data storage in mind, for example, databases, where a specific record of personal data can be isolated and erased or a search index can be delisted. When applied to LLMs, this regulation is pertinent to a technological reality in which personal data is ingested into a model's training and "baked" into its internal parameters rather than direct duplicates of the input data. 
While the original training data can be erased from the training dataset, the question remains how the influence of that personal information in the model's learned parameters can be erased from the model.
Alternatively stated, does the fact that data is no longer easily accessible or influential constitute a sufficient explanation? Analogous to \textit{Google Spain}, one might even posit the question of whether LLMs could legally forget personal information by being prevented from disclosing it, even if the data's remnant persists in its weights. 

The capacity of LLMs to regurgitate memorised or inferred personal data or a close paraphrase through internalised knowledge suggests that such information persists within the model's architecture, thereby rendering the model itself a container \cite{EuropeanCommission2024AILLMsDataProtection, Staab2023BeyondMemorization, Brown2020WhenIM} of personal data under the GDPR. Furthermore, if an LLM "knows" a fact, it may be able to respond to a multitude of different prompts (not a single, easily blocked query), in contrast to a database that can be queried for a specific entry. Hallucinations \cite{Huang2023SurveyHallucinationLLMs} further complicate matters – LLMs might output personal information that was never included in their training data, thereby blurring the line between what should be erased and what the model imagined. This is further compounded by the fact that research shows that memorisation is unavoidable \cite{Brown2020WhenIM}. This raises the legal argument that, in such cases, the model is not merely “inspired” by personal information, but may in fact embody it, thus becoming part of the erasure request. Simply erasing a data point from the training dataset does not satisfy the requirements unless it ensures that the information persisting in the model cannot be recovered or remembered. It is important to note that in the event of removing a specific data point from the original dataset following the training process, the model may still produce outputs influenced by that data, often in an unpredictable or paraphrased form. This influence encompasses the potential for inference, as delineated in accordance with WP29 Opinion 05/2014 \cite{WP29WP2162014AnonymisationFull}, signifying the capability to infer, with a high degree of probability, the value of an attribute from the values of a set of other attributes. In the context of LLMs, this phenomenon may arise when the model generates new content that reconstructs or approximates personal information from patterns it has learned, tracked or memorised, even with the erasure of the original data in the training dataset. Therefore, erasing personal data exclusively in the original training dataset does not comply with the legal requirements and its values if the model continues to behave as though the data were present. Controllers (LLM providers and deployers) must remove raw data records and ensure they are not used in future training or current processing.

\subsection{Forgetting in AI: The difficulties of eliminating learned influence}\label{difficulties}
In light of this, the question arises as to how this influence can be removed from the model. This is an especially pertinent question in the context of LLMs, where a sophisticated concept of erasing or forgetting is required, given the potential for these models to inadvertently retain and track personal information from their training data and knowledge, and the pervasive acquisition of knowledge. In the strictest sense, a model is said to have erased a data point if the resulting model is indistinguishable from one that has been retrained from scratch without that particular data point. This process involves the erasure of two key elements: firstly, the personal data from the training dataset that was utilised during the training phase and secondly, the removal of specific data points from the behaviour of the trained model. Conclusively, the implementation of Article 17 GDPR requires a reversal \cite{Shrishak2024AIComplexAlgorithmsEDPB} of the memorisation and influence of personal information by the model. This is characterised by three criteria \cite{Liu2024MachineUnlearningIn2024}: firstly, the model's inability to produce data or derived information when directly queried; secondly, a negligible influence on the model's predictions; and thirdly, the inability of statistical or probing techniques to reliably detect its prior presence.  The model's state is approaching a condition in which the data was never encountered. This is the ideal of machine unlearning – producing a model equivalent to one trained from scratch without the data. It is also posited that the model's parameters have been modified in such a manner that the statistical imprint of the data is removed. In practice, this is currently technically arduous and cost-intense. 

Bourtoule \cite{bourtoule2021machine} has identified several major challenges to this. Firstly, the influence of specific data points on model parameters is not yet fully understood. Consequently, a primary challenge lies in identifying all the ways in which the data influenced the model. This issue arises due to the model's inability to retain a discrete memory of individual data points unless they are memorised verbatim. Secondly, the stochastic nature of training, involving random sampling of batches of data from the dataset, batch ordering in terms of how and when they are processed, and optimiser behaviour, means identical training inputs can yield different model states.  Thirdly, the incremental and often distributed nature of training complicates the reversal of any specific contribution. Finally, the learning process itself is probabilistic, which complicates the process of tracing influence back to specific individual inputs. Once integrated, these models inherently lack the function to forget or discard specific data, as their architecture is designed to utilise all available information for optimal performance. Collectively, these features explain why enforcing Article 17 GDPR within LLMs cannot rely on traditional notions of erasure.

\subsection{The role of machine unlearning in addressing the post-training enforcement of Article 17 GDPR}\label{MU}
The absence of an inherent forgetting mechanism poses significant challenges to the implementation of Article 17 GDPR in the context of LLMs. Consequently, any erasure request requires post-training intervention. This concept is encapsulated by machine unlearning, which aims to eliminate the influence of a data point while maintaining the model’s overall performance. Machine learning literature \cite{bourtoule2021machine, Liu2024MachineUnlearningIn2024, nguyen2025survey, Xu2025MachineUnlearningSolutionsChallenges, EDPS2024MachineUnlearningTechSonar} classifies unlearning techniques into exact and approximate approaches. The objective of exact unlearning is to erase the influence of specific data points, thereby ensuring that the model behaves as if it were never trained on them. Strategies employed in this process include full retraining  and partial retraining. The most prominent for LLMs with access to training data is SISA \cite{bourtoule2021machine} (Sharded, Isolated, Sliced, and Aggregated). If a data subject requests the erasure of their data, only the specific part of the model that was trained on that particular shard needs to be retrained, thus saving time and resources. Exact methods provide robust guarantees of successful removal; however, they come at the expense of substantial storage and computational costs. In essence, these methods necessitate the retraining of submodels or the caching of intermediate states.

By contrast, approximate unlearning methods seek to diminish the impact of a data point without necessitating comprehensive retraining. These methods adjust the model weights by approximating the effects of eliminating the data from the training set. For instance \cite{Golatkar2019EternalSunshine, Warnecke2021UnlearningFeaturesLabels, nguyen2022markov, nguyen2025survey, Shrishak2024AIComplexAlgorithmsEDPB}, one may finetune to post-hoc adjust the model on a scrub dataset, emphasising examples that should not be forgotten, or even train with negative samples for the data to be removed. Alternatively \cite{KohLiang2017InfluenceFunctions, Shrishak2024AIComplexAlgorithmsEDPB}, influence function techniques seek to estimate which model parameters the data affected and to subtract that effect. Other innovative concepts \cite{cha2024learning, fan2023salun} include the deliberate "misclassification" or re-labelling of the target data points, thereby causing the model to learn the incorrect label for them, or the pruning of weights considered most salient for that particular data.  Some proposals suggest establishing a provenance trail of parameter updates (the "parameter deletion" idea \cite{Graves2021AmnesiacMachineLearning, Shrishak2024AIComplexAlgorithmsEDPB}) so that the effect of a data point can be inverted. Less intrusive alternative approaches \cite{feretzakis2024trustworthy, Barbera2025AIPrivacyRisksMitigationsLLMs, EuropeanCommission2024AILLMsDataProtection}, which are not per se machine unlearning approaches, propose a more streamlined and pragmatic solution, namely the implementation of filters and other guardrail  mechanisms designed to impede the dissemination of any content that might reveal personal information. 

While these techniques help reduce the risk of data exposure, compliance really depends on one key thing: whether any trace of the data is ideally, verifiably removed. From a legal perspective, the fundamental question is whether erasure and its protected values necessitates full and permanent removal of personal information from a model's influence, or if it is sufficient for that data to no longer be readily accessible or exert influence on the model's outputs. This distinction is key to establishing whether current machine learning techniques adhere to legal standards. In practical terms, and given the technical challenges involved, none of the aforementioned approaches has been shown to be a panacea. To clarify the differences between machine unlearning approaches and their degree of legal compliance, this analysis distinguishes between forgetting and erasure and situating the machine unlearning approaches within three categories: deletion, erasure and forgetting, and delisting or de-referencing, in order to align with the GDPR. Deletion can be defined as the removal of a source-level entry or specific output manifestation without eliminating the model-level influence of that data. Erasure denotes a more comprehensive intervention targeting both the relevant data and its operational impact within the model. The aim is to approximate the counterfactual state in which the model never processed the data. Forgetting encompasses measures that do not achieve full erasure, but which nevertheless reduce the practical significance of the data by weakening its retrievability, reproducibility or inferential strength. Such measures may therefore mitigate the persistence of personal data without fully eliminating its residual influence. The GDPR may only be met by the latter two. Therefore, not every intervention that reduces exposure should be considered compliant under the GDPR. For the purposes of this paper, the author generalises the approaches. Future work will focus specifically on this topic, examining differences between various machine unlearning approaches and guardrails. 

In the context of LLMs, the right to erasure entails erasing the data in the training data, retraining and modifying the model so that the specific content and all learned representations or influences of that data are no longer present. In essence the original model is discarded and a new model is trained as if the data in question never existed. This yields an exact unlearning of that data. An approximate exact unlearning is also true regarding SISA with the result of an updated aggregated model in which the contribution of that data point has been purged. Essentially, the model’s parameters are adjusted to match a counterfactual state in which the data had never been used. Consequently, SISA fulfils the concept of approximate erasure, aligning with the GDPR-style erasure principle. 
By contrast, forgetting can be understood as loss or gradual loss of a data points influence achieved through targeted model modifications. This resembles selectively weakening memory traces: The information becomes less influential and retrievable, but it may not be fully eliminated. If residual influence persists, this may shift the legal characterisation from erasure and towards mere deletion, which does not satisfy GDPR requirements. Crucially, not all residual influence constitutes continued processing of personal data. Residual influence that cannot reasonably be exploited to identify an individual or to infer personal attributes does not, in itself, amount to ongoing processing. Conversely, where such residual influence enables identification or inference with a non-negligible probability, the data must still be regarded as personal. Accordingly, the legal sufficiency of forgetting hinges on whether any remaining influence is demonstrably non-identifying and non-inferable.

Against this backdrop, the efficacy of fine-tuning and other approximate approaches in achieving forgetting – akin to erasure in instances where no access to the training data exists – depends on several factors. These include the extent of residual influence, the controller’s access to the training data as well as the retention of original data. In intent, it roughly maps to erasure, but without 100\% certainty and may require demonstrating that any remaining data influence is negligible or random, or that the personal data is no longer identifiable. From a legal perspective, this means that LLM providers or deployers using approximate unlearning should perform rigorous verification and testing. If the remaining influence is so minimal that the data subject can no longer be identified, this could be analogised with the concept of anonymisation, whereby the data is no longer considered personal. The legal validity of such approaches and their classification as erasure, is thus dependent on the presence of an effective verification process to ensure the absence of personal data traces in the model. Whilst the objective of approximate unlearning approaches is to ensure the removal of personal information is persistent, it is acknowledged that re-incorporation of personal data from the training dataset is a possibility. Furthermore, traces of such data could potentially be embedded within the model. Consequently, in instances where training data remains accessible and there is no verification that no traces of personal data remain in the model, this is also classified as simple deletion rather than erasure. Such scenarios do not comply with the GDPR.

A further category is delisting or de-referencing, which originates in the search engine context. In that context, delisting involves removing references or pointers to information, thereby restricting access, as exemplified by the CJEU’s \textit{Google Spain} ruling, while the underlying data may nonetheless continue to exist in other locations. Transposed to LLMs, delisting could be conceptualised as a directive to the model to refrain from producing specific information, akin to adding a name to a do-not-output list or approximate machine unlearning approaches. Where access to the training data is unavailable, certain approximate approaches that reduce the reproducibility or accessibility of specific information—without reversing the underlying learning—may be more accurately characterised as forms of de-referencing rather than machine unlearning in the strict sense. De-referencing in this sense bears notable similarity to the concept of delisting in scenarios where the LLM provider has no access to the training data. Nevertheless, de-referencing is a broader concept and in essence, involves the deliberate dissociation of specific attributes derived from inferences within the model’s internal structure. In instances where training data remains accessible, this operational similarity is found to be considerably diminished. In such cases, any de-referencing within the current model is merely a form of temporary output suppression, as nothing is removed from the model’s training-derived memory and the retained data could be re-incorporated into the model through retraining or fine-tuning, or may also be bypassed. What is removed is either the model’s ability to output the data or a particular stored fact. This limitation is particularly evident in guardrail mechanisms. Guardrails do not erase personal data from the model’s internal representations or substantially weakening its memory traces; rather, they patch or mask the model’s behaviour to prevent specific disclosures. As such, in the author's analogy, they could be classified as simple deletion mechanisms and thus do not align with the GDPR.

This gradation of erasure and deletion shows the difficulties of the enforcement process in LLMs. In contrast to the primary objective of search engine delisting, which is to restrict public access, the objective in LLMs is at least the verified elimination of influence. In accordance with the authors' classification, SISA fulfils the Article 17 GDPR requirements, while fine-tuning satisfies these only if the personal data contained within the training data (if accessible) and the residual traces from the data in question are verifiably erased. It is evident that guardrail mechanisms, including output suppression, are not in accordance with Article 17 GDPR.

\subsection{Balancing fundamental rights and the feasibility of machine unlearning approaches}\label{Balancing}
Upon establishing the technical parameters of lawful erasure, it is imperative to examine how these requirements interact with competing fundamental rights through a balancing test. For the purpose of illustration, the following use case is presented, drawing upon real-life examples \cite{BBC2025ChatGPTArticle, Independent2023ChatGPTLawProfessor}: ChatGPT repeatedly produces the erroneous assertion that a distinguished law professor has been accused of murdering his own children. This particular instance of hallucination, wherein the model fabricates responses, poses a significant threat to the professor's reputation and privacy. The professor, as the data subject, seeks erasure of any personal data in the model that is producing this defamatory falsehood. Upon receipt of the professor's lawful erasure request, it is Open AI's responsibility as the controller to determine whether the rights of others or their own justify interfering with the professor's right to data protection and privacy. Article 17 GDPR grants data subjects the right to request the erasure of personal data that is inaccurate, for example, which is also a violation of the principles of data accuracy and fairness (Article 5(1)(d) GDPR), or unlawfully processed. This right is rooted in Article 7 and 8 CFR, which guarantees respect for private life and the protection of personal data. These rights reflect individual autonomy and the power to shape one’s digital presence. However, Article 17 GDPR is not absolute and may be overridden where countervailing rights or interests prevail, provided such interference complies with Article 52(1) CFR. This means that it must respect the essence of the right and satisfy the proportionality test.

The countervailing rights claimed by OpenAI include freedom to conduct a business, Article 16 CFR, which encompasses the freedom to leverage lawfully obtained data to build innovative products, monetise its models, and to design its internal processes, including technical architectures, in a commercially viable manner. The imposition of excessive constraints on data usage, or the requirement of costly re-engineering for each erasure request, has the potential to compromise the economic viability. OpenAI has expended a considerable amount of resources on training; retraining or significantly altering ChatGPT to forget certain data could entail a substantial economic cost \cite{cottier2024rising, maslej2024artificial}. Another potential countervailing right is freedom of expression and information, Article 11 CFR, which encompasses both OpenAI's freedom to impart information and the public’s freedom to receive it. OpenAI might claim that removing such content from its model would amount to a form of censorship or revision of knowledge, potentially hindering the free flow of information, especially since the professor is a public figure. However, as established in the \textit{Google Spain} ruling, these rights do not automatically take precedence over the rights of data subjects. Furthermore, they are only relevant insofar as they are based on lawful conduct \cite{Brkan2019EssenceEUFundamentalRights, Kuner2019EssenceFundamentalRights}, which could be denied in this case. Given that the hallucinated information is false, the initial processing is arguably unlawful, and any continued retention or use becomes increasingly difficult to justify. Although the GDPR does not require perfect accuracy at all times, the persistence of such fabrications carries heightened risk. This is also highlighted by the fact that of existent structural power asymmetries between data subjects and LLM providers and deployers. OpenAI retains exclusive control over model weights, training data and erasure mechanisms, while individuals lack transparency and bargaining power. Balancing must be seen in this case not merely as a rights-vs-rights calculus, but as a countermeasure to systemic inequality in digital infrastructures. If erasure is not guaranteed, OpenAI’s rights cannot be considered lawful.

OpenAI facilitates the erasure of interaction logs or accounts, thereby ensuring that these records are excluded from subsequent training processes. However, this does not clarify how erasure requests beyond the erasure of interaction logs will be pursued. Nevertheless, in their GPT-4 model system card \cite{OpenAI2023GPT4SystemCard} and transparency and content moderation website \cite{OpenAI2025TransparencyContentModeration}, OpenAI mentions measures that indicate that certain output could be blocked. It should be noted that this does not guarantee the removal of personal information already embedded in the model. The management of these requests remains ambiguous, there is, however, documented evidence indicating that the erasure requests, as outlined below, were not initiated within the stipulated timeframe of "without undue delay” and was limited to the blocking of the dissemination of personal information in the outputs. In light of the use case in which ChatGPT produced a fictitious account of a child murderer, Noyb has filed a second complaint \cite{NOYB2025OpenAIComplaintRedacted} against OpenAI. With regard to the first complaint \cite{NOYB2025ChatGPTFalseInformation}, OpenAI simply argued that they were unable to correct the data. They are only capable of blocking data on specific prompts with the false information persisting within the system. Following the second complaint, OpenAI has updated its model. ChatGPT has been further enhanced to facilitate internet-based research into individuals upon request. Nonetheless, erroneous data may persist within ChatGPT due to the inherent characteristics of LLMs. Absent the retraining of the model, the individual is left with no means of absolute certainty regarding the full or partial erasure of the output and the data’s traces in the model. These real-world practices \cite{Heise2024CopilotDefamation, Reuters2023ChatGPTDefamationGDPR} underscore the discrepancy between theoretical frameworks and practical implementation, demonstrating that enforcing data subjects' rights in LLMs engenders not only technical but also procedural challenges. Without effective erasure, there is a risk that individuals could lose control over their personal information once it has been absorbed into the memory of LLMs, resulting in perpetual exposure. This would also put other protected values at risk of diminishing completely. In essence, the existence of the right is currently being denied on the grounds of its inherent nature and the absence of adequate pre- and post-measurement protocols.
Consequently, Article 11 and 16 CFR cannot serve in this case as legitimate grounds for not fully complying with an erasure request. In this particular use case, the professor’s erasure request should take precedence from the outset. In the absence of a legitimate ground under Article 52(1) CFR, no countervailing right exists that can be weighed against the data subject's right to privacy and data protection. As a result, the data must be erased without further balancing.

However, the question remains of how the data can be fully erased technically, and of which machine learning approach might be proportionate and feasible. 
SISA is highly suitable for achieving erasure. By design, the model is intended to remove all influence of the targeted personal information. In principle, the model after unlearning is equivalent to a model that never had that data during the training process. This approach is directly aligned with the objective of Article 17 GDPR. Nevertheless, the suitability may be constrained if SISA is not incorporated from the initial stage of development. Conversion to a SISA paradigm post hoc may not be a viable option. It is posited that enforcing Article 17 GDPR may require drastic measures that impinge heavily on the controller's rights, thereby raising the question of whether SISA is truly necessary or if less onerous alternatives could suffice. In principle, if implemented correctly, SISA provides robust assurance \cite{Liu2024MachineUnlearningIn2024} that unlearning data does not contribute to other components of the model. This provides data subjects with a high degree of certainty that their personal information has truly and irreversibly been erased from the LLM. Nevertheless, this is achieved by imposing a substantial burden (but in most cases less than full retraining). SISA essentially necessitates a partial rebuild of the LLM, which can incur substantial costs, potentially result in performance implications, and is constrained by architectural limitations. 
Other methods may be less intrusive. 

\subsubsection{Guardrails}\label{GR}
A potential solution to the problem of purging the model's training data would be to prevent the model from revealing the data in output. The process of output filtering entails the implementation of a rule-based or AI-based filter on the LLM's responses, with the objective of scanning and removing (or refusing) any content that contains specific personal data or falls within sensitive categories. For instance, OpenAI apparently already engineered ChatGPT to decline responses pertaining to specific personal information or to refrain from generating outputs that encompass said information – a process referred to as guardrailing. This approach is designed to mitigate the most direct harm – the model revealing the information – through a filtering process that is less intrusive to OpenAI’s business model, as it does not necessitate any alterations to the trained model. The model will continue to generate output; however, prior to reaching the user, the system intercepts and suppresses any components that contravene the erasure request. From a commercial perspective, the repercussions of output filtering are predominantly confined to the development and maintenance of the filter system itself. A negligible decline in functionality may occasionally occur, wherein the model may exhibit a reluctance to process queries. This is a negligible cost when juxtaposed against the reengineering of the model. 

However, this approach is, in effect, a superficial remedy – a "band-aid" \cite{EDPS2024MachineUnlearningTechSonar} that covers the symptoms (the model's output) rather than curing the underlying issue; and this approach has its limits. The efficacy of this approach depends on the ability to accurately identify what should be filtered. Secondly, the efficacy of output filtering may be circumvented or compromised \cite{zhang2025right, krishna2020reformulating, CEDPO2023GenerativeAIDataProtectionImplications} if the model employs indirect methods to utilise the data in its responses. Guardrails does not fully comply with the data subject's rights. Even when it is suppressed at output, the model continues to process the personal information internally. If the objective is to erase or even merely forget the data, mere suppression may not comply with the letter of the law. Article 17 GDPR stipulates that erasure of data should be carried out, which is defined as the removal of the data from all processing activities. In this context, the model effectively continues to hold and process personal information within its parameters; the filter merely prevents this information from being revealed. EDPB \cite{EDPB2024Opinion28AIModels} has cautioned that such measures do not constitute genuine removal and may therefore not satisfy the controller's legal obligations if used in isolation. Furthermore, output filtering does not prevent indirect use of the personal information in the model's reasoning. For instance, even if the model is prohibited from stating "Jane Doe lives at 123 Main St, Maastricht", the internal weights influenced by this fact could affect other outputs – for example, the model might, when asked for Jane's city, provide a hint. Bypasses can occur despite the presence of filters. 
Consequently, while output filtering\footnote{Based on this assessment, prompt blocking, which is another form of guardrails, will not be considered here, as this measure is similar to output filtering, which is a relatively lightweight measure that shares most of the same limitations.} can be regarded as a complementary safeguard, it is unlikely to be a substitute on its own. It could be argued that this constitutes a provisional measure, to be implemented until a comprehensive unlearning process can be undertaken – with particular emphasis on averting any potential harm while an erasure request is being processed in a timely manner. As a standalone solution, however, it does not respect Article 17 GDPR. It appears that actual unlearning (i.e. the removal of the data's influence) is necessary to ensure the protection of the data subject's rights in most cases, despite the associated costs.

\subsubsection{Compliance through gradual removal}\label{gradremoval}
An alternative approach would be to refrain from altering the current model and instead ensure that personal data is excluded from all future training cycles. A significant number of LLM deployers \cite{OpenAI2024ModelReleaseNotes, GoogleCloud2025GenerativeModelVersions} release updated models on a regular basis. The principle underpinning this approach is that, upon training of the subsequent version of the model, the data subject's personal data will have been erased from the training dataset. Consequently, the new model will be devoid of any personal data. The current model, which still contains it, will eventually be deprecated or superseded by the new version. This approach can be regarded as a form of compliance by gradual removal, whereby problematic data is naturally eliminated as models are updated over time. It should be noted that the primary disadvantage of this approach is that the data subject’s rights are not immediately protected. Article 17 GDPR stipulates the requirement for erasure to be effected "without undue delay", Art, 12(3), Recital 59 GDPR. Such a delay \cite{Meta2023LlamaModelCard}, if permitted, could result in a period of months or even years before the data in question could be erased. A further issue is that the current model will continue to pose a risk to privacy. It could be argued that if the release of the new model is imminent and the old model can be closely regulated in the meantime (for example, with fine-tuning and/or output filters to mitigate any leaks), this could be an acceptable balance. The author firstly deems the latter as a stand-alone measure insufficient for Article 17 GDPR and, secondly, considers that, within the prevailing legal framework, the delayed erasure of such information may be deemed non-compliant if it is relied upon as an isolated solution.

\subsubsection{Fine-tuning}\label{ft}
Another potential approach that may be considered less intrusive is fine-tuning. This could entail fine-tuning the model with a negative gradient on the data or other techniques that serve to minimise the influence of that particular data point. It is evident that approximate methods are faster and less costly than retraining; therefore, they would be less onerous on the controller. The controller would be required to allocate technical resources to develop or use an editing algorithm and to verify the model's functionality once edited. This would constitute a one-time or occasional cost, not a fundamental alteration to the model's construction. It is reasonable to hypothesise that the model's overall quality is not significantly diminished, as the edits are localised – in an ideal scenario, only the specific pieces of knowledge about the data subject are affected, with the rest of the model's performance remaining unaffected. Research \cite{mitchell2021fast} has indicated that fine-tuning or similar weight-editing can significantly reduce a model's ability to output specific memorised data; therefore, this could be considered an equally effective means. EDPB \cite{EDPB2024Opinion28AIModels} has listed addressing data regurgitation or memorisation through unlearning techniques as a measure to help balance interests in AI development, which implies that fine-tuning can be a suitable mitigation. 

Given its approximate nature, the process of fine-tuning may, however, result in the presence of residual traces \cite{Golatkar2019EternalSunshine, hsu2025are}. The weights of the model are not explicitly partitioned by data point, meaning that the influence of one training example may be intermingled with many others. It is important to note that fine-tuning can only serve to reduce the influence and cannot currently mathematically guarantee \cite{Golatkar2019EternalSunshine, hsu2025are} its complete removal. Furthermore, there is a possibility that personal information may be indirectly inferred, or that some remnants may persist, thus not meeting the standard of never having been trained on it. Additionally, while it is easier to apply to existing models and maximise the loss on the data to be forgotten, fine-tuning may suffer from catastrophic unlearning, whereby erasing specific knowledge can degrade unrelated capabilities or general knowledge. This also needs to be taken into account. 
In the event that fine-tuning techniques are not found to be entirely reliable, for instance, if they are observed to forget information only partially or can be reversed by specific queries, a data protection authority or court may consider them to be not genuinely equivalent to (partial) retraining. In order to ensure full compliance, a controller may be required to perform multiple targeted edits and conduct a thorough test of the model to verify that the data subject cannot be identified through any query. Such a task is a feasible undertaking in principle; however, the complexity increases in proportion to the quantity of personal information concerning the individual that is incorporated within the model. The onus is on the controllers to demonstrate that an approximate unlearning method is sufficient to safeguard the individual's rights to (almost) the same level as exact unlearning. The necessity calculus is shown to shift in their favour if they demonstrate their ability to achieve this. 

\subsubsection{Interim Conclusion}\label{iconcl}
Beyond these legal tests lie technical realities, rendering SISA technically challenging, economically expensive, and environmentally wasteful, and thus, the feasibility \cite{HigaBedikianCosta2025RTBFDead} of compliance is in most cases questionable. The financial and temporal implications of modifying the model's architectural framework may prove to be disproportionate. It is also important to note that repeated retraining or on-the-fly modifications of the model may result in a degradation of its performance and the introduction of unpredictable effects \cite{EDPS2024MachineUnlearningTechSonar}. Applying numerous individual unlearning patches could potentially compromise the stability and reliability of the model. Furthermore, the field of machine unlearning research is currently in its infancy, though it has already begun to yield results. Although certain techniques do exist, these often require complex procedures and can result in model degradation and uncertainty regarding the extent of erasure. Any legal requirement should consider the actual state of technology and not merely theoretical possibilities. The GDPR considers the available technology and the cost of implementation when stipulating the erasure from third parties, Article 17(2) GDPR. By analogy, it could be contended that when erasure from a model is found to be exceedingly arduous, full implementation of the request may be moderated by what is reasonably feasible (fine-tuning vs SISA), but difficulty alone does not negate obligations. This implies that erasure in LLMs is not an all-or-nothing concept but admits degrees of approximation. However, approximation does not equate to permissiveness. Any residual influence must be demonstrably non-identifying and non-inferable, or ideally meet this threshold, and controllers bear the burden of demonstrating that this threshold has been met. Technical difficulty alone cannot justify acceptance of weaker standards. Any refusal to erase data due to design limitations contradicts the principle of privacy-by-design under Article 25 and accountability under Article 5(2) GDPR. Where a controller fails to implement mechanisms enabling erasure and not eg. only suppressing it, it may be barred from processing such data in the first place. This is further substantiated by EDPB, which cautions that if the initial processing was unlawful, the result of enforcement could be “erasing part of the dataset […] or […] the AI model itself,”\cite{EDPB2024Opinion28AIModels} though it notes this must be proportionate and considers if retraining is possible as a mitigation. It is, therefore, not permissible for controllers to dismiss erasure claims on the grounds of technical difficulties or business needs. Technical infeasibility may justify alternative compliance measures, it does not negate the obligation to comply. Although it is challenging to achieve the full erasure of personal information from LLMs, the law requires controllers to take specific measures to comply with erasure requests in a timely manner, while ensuring that the essential nature of their services is not compromised. 

Table~\ref{tbl1} summarises a simplified categorisation of machine unlearning approaches by comparing machine unlearning approaches according to their effectiveness, degree of internal data removal, empirical verifiability, Article 17 GDPR compliance, verification requirements, access to the original training data, residual privacy risks and operational or governance costs. It shows that SISA and full retraining provide the strongest basis for erasure, whereas guardrails remain insufficient as a standalone measure and approximate fine-tuning methods depend on rigorous verification of residual influence.

\begin{table*}[!t]
\centering
\caption{Comparison of machine unlearning approaches}
\label{tbl1}

\scriptsize
\begin{tblr}{
  width=\textwidth,
  colspec={
    X[1.30,l,m]
    X[0.85,c,m]
    X[1.25,c,m]
    X[1.35,c,m]
    X[0.90,c,m]
    X[0.90,c,m]
  },
  hlines = {0.45pt, black!65},
  vlines = {0.45pt, black!65},
  row{1,2} = {bg=headerblue, font=\bfseries},
  column{1} = {font=\bfseries},
  rows = {rowsep=2pt},
  columns = {colsep=3pt},
}

\SetCell[r=2]{c,m,bg=headerblue,font=\bfseries} Criterion
& \textcolor{darkred}{Deletion}
& \textcolor{darkred}{Deletion/Erasure}
& \textcolor{darkred}{Deletion/Forgetting}
& \textcolor{darkred}{Erasure}
& \textcolor{darkred}{Erasure}\\
& Guardrails
& Approximate methods\textsuperscript{a}
& Approximate methods\textsuperscript{b}
& SISA\textsuperscript{c}
& Full retraining \\
Effectiveness
& \SetCell{bg=softred} Low
& \SetCell{bg=softyellow} Medium
& \SetCell{bg=softyellow} Medium
& \SetCell{bg=softgreen} High
& \SetCell{bg=softgreen} High \\
Internal Data Removal
& \SetCell{bg=softred} None
& \SetCell{bg=softyellow} Partial
& \SetCell{bg=softyellow} Partial
& \SetCell{bg=softgreen} Near-complete
& \SetCell{bg=softgreen} Complete \\
Empirical Verifiability
& \SetCell{bg=softred} Low
& \SetCell{bg=softyellow} Medium
& \SetCell{bg=softyellow} Medium
& \SetCell{bg=softgreen} High
& \SetCell{bg=softgreen} High \\
Compliance with Art. 17 GDPR
& \SetCell{bg=softred} Insufficient
& \SetCell{bg=softyellow} Conditional
& \SetCell{bg=softyellow} Conditional
& \SetCell{bg=softgreen} Strong
& \SetCell{bg=softgreen} Strong \\
Verification Required
& \SetCell{bg=softred} Insufficient
& \SetCell{bg=softyellow} Yes
& \SetCell{bg=softyellow} Yes
& \SetCell{bg=softgreen} No
& \SetCell{bg=softgreen} No \\
Access to Original Training Data
& \SetCell{bg=softgrey} No/Yes
& \SetCell{bg=softgrey} Yes
& \SetCell{bg=softgrey} No
& \SetCell{bg=softgrey} Yes
& \SetCell{bg=softgrey} Yes \\
Risk of Re-identification
& \SetCell{bg=softred} Very High
& \SetCell{bg=softyellow} Medium
& \SetCell{bg=softyellow} Medium
& \SetCell{bg=softgreen} Low
& \SetCell{bg=softgreen} Low \\
Residual Influence Risk
& \SetCell{bg=softred} Very High
& \SetCell{bg=softyellow} Medium
& \SetCell{bg=softyellow} Medium
& \SetCell{bg=softgreen} Low
& \SetCell{bg=softgreen} Low \\
Operational Cost
& \SetCell{bg=softred} Low
& \SetCell{bg=softyellow} Medium
& \SetCell{bg=softyellow} Medium
& \SetCell{bg=softorange} Medium-High
& \SetCell{bg=softred} Very High \\
Governance Support Required
& \SetCell{bg=softgreen} Minimal
& \SetCell{bg=softyellow} Moderate
& \SetCell{bg=softyellow} Moderate
& \SetCell{bg=softred} High
& \SetCell{bg=softred} Very High \\

\end{tblr}

\vspace{0.2em}
\begin{minipage}{0.96\textwidth}
\tiny
\textsuperscript{a} Approximate unlearning by fine-tuning with access to the original training data.\\
\textsuperscript{b} Approximate unlearning by fine-tuning without access to the original training data.\\
\textsuperscript{c} SISA refers to partial retraining using a sharded, isolated, sliced, and aggregated training structure.
\end{minipage}

\vspace{-0.4em}
\end{table*}

While machine unlearning methods such as SISA offer an erasure-by-design architecture that aligns closely with the legal requirement to remove data from processing, they face architectural and scalability constraints and are costly. By contrast, fine-tuning offers a more feasible and lower-cost approximation of unlearning,
reducing a model’s reliance on particular data points without requiring full retraining. While promising in terms of practical deployment, residual risks and the lack of formal guarantees raise questions about its sufficiency for achieving full compliance and data removal. Fine-tuning is, nevertheless, the prevailing practical approach for numerous LLM providers and deployers at present. If the objective is to ensure that the model behaves as if it had never seen the data, then fine-tuning may not achieve this perfectly. If the objective is to protect the individual from harm, then fine-tuning can achieve that in numerous instances. For example, if an LLM inadvertently stores a person's telephone number, one potential solution is to implement a rapid modification or filtration process. This hypothesis is predicated on the assumption that the number never actually becomes visible due to the efficacy of these safeguards. However, suppose an LLM were to have a more profound influence on an individual's sensitive personal narrative – such as in the professor’s case, a data protection authority might require substantiated evidence of full removal. The implementation of less intrusive measures, such as output filters, could serve as (and only) an additional protective measure. They do not fulfil erasure obligations on their own. Nevertheless, the onus is on the LLM providers and deployers to demonstrate the efficacy of these measures. In numerous documented instances, LLMs \cite{Olejnik2023ChatGPTPolandGDPR, Reuters2023ChatGPTDefamationGDPR, TechCrunch2024ChatGPTDefamationNorway, Heise2024CopilotDefamation} have been observed to reveal personal information despite an erasure request, thereby demonstrating the inadequacy of current safeguards.

\section{Towards a pragmatic solution?}\label{}
The process of unlearning, particularly in the context of approximate methods, carries with it a risk that the controller may claim to have erased the data, yet find it challenging to substantiate this claim with ease. While personal information may still be contained within an LLM after an erasure request, there is no clear way for data subjects or data protection authorities to verify or audit this. In accordance with Article 5(2) and Article 24 GDPR, the controller is required to demonstrate compliance with the stipulated obligations. EDPS \cite{EDPS2024MachineUnlearningTechSonar} advocates the implementation of verifiable evidence of unlearning, data ownership verification and audits for potential privacy leaks to ensure comprehensive protection and to instil user confidence. Notwithstanding a controller's assertion that they have employed an unlearning method, the verification process is arduous. There is no widely accepted proof that a model has fully unlearned personal information. This absence of transparency erodes public trust. The process of unlearning, particularly in the context of approximate methods such as fine-tuning, carries with it a risk that the controller may claim to have erased the data yet struggle to easily substantiate this claim. A similar issue, albeit more serious in some respects, arises when controllers rely on guardrails or output filters. Such measures may suppress disclosure without attempting to remove the influence of the data from the model. This provides an even weaker basis for claiming erasure than approximate unlearning methods. From a legal perspective, this raises critical accountability questions: how can a controller demonstrate, as required by Article 5(2) and 24, as well as Article 12 GDPR, that a user’s information has been erased from a model? And how can data protection authorities or the data subject verify this action? Robust compliance verification mechanisms are therefore necessary.
Researchers \cite{Xu2025MachineUnlearningSolutionsChallenges, xue2025towards} have initiated an exploration of verifiability, acknowledging that integrating trust within the process constitutes an unresolved research challenge. In the context of fine-tuning, a potential avenue for assessment could involve the model's capacity to retain user data. In principle, membership inference or other privacy attacks \cite{shokri2017membership, deepak-etal-2025-identifying} can be used to test whether a model's outputs reveal the presence of specific training records. Providers may be able to demonstrate that their unlearning algorithm was executed and that internal tests – for example, re-running the user's prompts – no longer return personal information. The utilisation of techniques such as machine unlearning verification – a process that involves ascertaining that the model no longer responds to prompts regarding personal information – would serve to complement the erasure process, thereby confirming its efficacy \cite{WMDPBenchmark2025}. The process of machine unlearning, therefore, necessitates the implementation of auditability and verification mechanisms to ensure the effective erasure of personal information from the models in the future.
At present, ensuring compliance frequently signifies the combination of techniques, for example, fine-tuning, output filtering and comprehensive testing for leakage. The AI industry is in the early stages of developing tools and systems required for selective forgetting, with considerable work yet to be done. Until machine unlearning techniques can be scaled up and validated, a robust solution is needed to ensure requests are complied with in accordance with Article 17 GDPR.

A practical solution would require LLM providers and deployers to implement layered mitigation strategies until a comprehensive unlearning process can be undertaken. A potential approach would be to initiate the training of a shadow model based on SISA. Concurrently, the other model should implement sufficient safeguards that go beyond simple guardrails. Based on the aforementioned points, the author proposes - besides output filtering or similiar approaches as a complementary safeguard - the following two-tier approach:
It could be argued that if the probability of the model outputting personal information falls below a certain low percentage, the initial risk is mitigated through (simple) fine-tuning to the extent that it can be considered erased. This is on the condition that, with the next full retraining, the personal data will be erased from the training data and the model will subsequently be trained without it (even batched processing of several erasure requests). This is closely related to the notion of proportionality. If the process of extracting personal information becomes essentially impractical and the model does not readily yield it, the spirit of erasure and its underlying values might be considered achieved. However, this is contingent upon the evaluation of residual risk being deemed sufficiently minor and predicated on the assumption that the personal information never actually becomes visible due to the efficacy of these safeguards. If an LLM were to exert a more profound influence on an individual's sensitive personal narrative, additional safeguards may be necessary. This may be the appropriate approach in the professor’s case. If the LLM leaks personal data, and there is substantiated and verifiable evidence of personal information inference in the LLM and if the balancing test favours the data subject and erasing personal information is deemed detrimental, the combination of techniques, for
example, fine-tuning and comprehensive testing for leakage or the immediate retraining of the LLM may be considered necessary. This scenario is relevant in cases where alternative removal methods are ineffective. This could also align with EDPB's guidelines \cite{EDPB2019Guidelines5_2019RTBFSearchEngines}, which mention exceptional cases where full erasure may be necessary if the processing of LLMs is deemed unlawful. It is recommended that data protection authorities adopt an explicit approach in requesting retraining, specifying an appropriate timeframe, from the outset. The temporal parameters of this term, as well as the temporal limits of a satisfactory temporary solution, require elucidation. A process involving successive stages could be adopted. This could result in a more nuanced enforcement of Article 17 GDPR, ensuring the effectiveness of erasure while recognising that erasure in LLMs is a matter of both compliance and infrastructural sovereignty, and not rendering LLMs ungovernable.

\section{Conclusion}\label{}
This analysis has demonstrated that, in principle, the right to erasure under Article 17 GDPR can (partially) be applied to LLMs; however, its practical enforcement is fraught with technical and procedural challenges. The legal framework and its underlying values, which are based on the principles of lawfulness, accuracy and proportionality, requires mechanisms that can effectively eliminate personal data and its influence on model behaviour. While exact machine unlearning methods such as SISA offer an erasure-by-design architecture that aligns closely with the legal requirement to remove data from processing, they face architectural and scalability constraints and are costly. By contrast, fine-tuning offers a more feasible and lower-cost approximation of unlearning, reducing a model’s reliance on particular data points without requiring full retraining. While promising in terms of practical deployment, residual risks and the lack of formal guarantees raise questions about its sufficiency for achieving full compliance and data removal. Guardrails and delayed retraining cycles may serve as supplementary mitigation measures, but they do not fulfil erasure obligations on their own. This analysis highlights that while technical infeasibility may influence the required form of compliance, it cannot negate the duty to erase. Instead, controllers must demonstrate that their chosen mitigation achieves a comparable level of protection, particularly in high-risk cases. If erasure cannot be meaningfully implemented and credibly demonstrated, a fundamental right risks remaining formally recognised but becoming practically symbolic. The difficulty therefore extends beyond individual complaints to the structural question of whether EU law can still govern informational memory at scale. As such, erasure in LLMs cannot be understood as a purely technical or legal operation, nor as a binary act of erasure, but must instead be conceptualised as a functional, adaptive and interpretative process aimed at reconciling individual rights with the realities of large-scale, probabilistic computation. Overall, enforcing erasure rights in LLMs requires recalibrating the relationship between legal requirements and system architecture. This requires a shift from reactive filtering or ad hoc measures to systemic, privacy-aware design. Training processes must support traceability, architectures must allow for modular erasure and unlearning or erasure strategies must be chosen based on risk sensitivity, feasibility and proportionality. While machine unlearning is not a universal solution, it is a viable tool for partly, and ideally fully in the future, meeting the GDPR's normative demands. 

Ensuring that Article 17 GDPR remains practically effective in AI systems, and building that effectiveness into a future European AI governance regime, is thus a condition of the Union's capacity to govern AI in accordance with its own values. Future research should move beyond this simplified classification by developing a more refined taxonomy of deletion, forgetting and erasure, while also clarifying when residual influence remains capable of enabling identification or inference, as well as establishing verification standards for demonstrating that remaining traces are legally irrelevant. Furthermore, future work will shift from being primarily theoretical to demonstrating proof of concept.

\printbibliography 

\end{document}